\documentclass{ragtime}

\usepackage{amsthm}
\usepackage[mathscr]{euscript}
\usepackage{times}
\usepackage{txfonts}
\usepackage{color}
\usepackage{dirtytalk}
\usepackage[T1]{fontenc}
\usepackage[utf8]{inputenc}
\usepackage[english]{babel}

\title[Black hole formation]
      {Black hole formation from failed supernovae: theory and observations}

\author[K. Maltsev % Run. head authors: separate names with commas,
            ]%    Now let's start the paper title authors:
       {Kiril Maltsev\\ % Makes referencing superscript `1'
        \\% Termination of authors' block; if
        \ins{}\hspace{-0.5mm}Max-Planck-Institute for Astronomy, %\splitins[1]% This is how to break an
        Königstuhl 17, 69117 Heidelberg,
        Germany\\% Termination of the first affiliation.
        \ins{}\hspace{-0.5mm}\Email{kmaltsev@mpia.de}} % This is how to present E-mail.

\coentry{J. Cimrman}{RAGtime Proceeding Example}

\begin{document}

% Citation of references in abstract should generally be avoided to
% ensure self-consistency of the abstract.  If you do insist on citation(s)
% within the abstract, you should use the \bibentry command, which forces
% the _complete_bibliographic_entry_ to appear in the abstract.
% With the `nonatbib' optional class argument this feature is not available.
	\begin{abstract}
	In this work, we investigate some of the theoretical and observational arguments for stellar-mass black hole (BH) formation through the failed explosion of massive stars undergoing iron-core collapse at the end of their lives. We review the conditions under which 1) the iron-core collapses, 2) the collapse does not initiate a neutrino-driven supernova (SN) explosion and 3) the infall of the proto-neutron star results in the formation of a gravitational singularity. Observations high-mass X-ray binaries, of detached BH-star binaries and of binary BH mergers all independently support the existence of dark compact objects with masses beyond the maximal neutron star stability mass. The observationally inferred negligible natal kick of some of these systems, such as \textit{Cygnus-X1} and \textit{VFTS-243}, disfavours their explosive origin. The statistical distribution of observed masses of BH candidates in detached BH-star binaries and binary BH mergers is in good agreement with what we predict using a recently introduced statistical core-collapse SN model. Our analysis supports the view that failed SNe are the dominant stellar-mass BH production channel, though that they address the red supergiant problem only partially. We point out that while observed dark object masses are consisted with BH masses grown through the continued accretion of material from the collapsing progenitor star, the observations do not straightforwardly exclude horizonless singularity-free BH mimickers. Accepting stellar-mass BH formation, we argue that the naissance of a geodesic incompleteness singularity is real but % their gravitational field is a real, while 
	the prediction of locally infinite curvature 
	an artifact indicating General Relativity theory breakdown.
	%an artifact prediction of General Relativity theory. % being formulated upon non-quantized Lorentzian geometry.
	\end{abstract}

% The key words are to be separated by the N-dash surrounded by spaces,
% the left one non-breakable.  The name concatenation like Kerr--de~Sitter
% should also be typed with N-dash but with no spaces around (compare,
% e.g., Levi-Civita, which is a~single person):
	
	\section{Introduction}\label{sec:intro}
	Among the many stars in our Universe are those rare ones that do not terminate their lives as white dwarves, and instead have cores hot enough to ignite neon burning \citep[e.g.][]{Tauris2015}. These then evolve through the advanced burning phases up to the formation of an iron-core \citep[e.g.][]{Weaver1978, Kippenhahn1990}. When the iron-core -- supported by electron degeneracy pressure and thermal effects -- exceeds its effective Chandrasekhar mass \citep{Timmes1996}, it collapses. The gravitational collapse of the iron-core heats it up, but iron-group elements have the highest nuclear binding energies per nucleon number \citep{Weizsäcker1935}. Therefore, instead of initiating exothermic nuclear fusion as in the core-collapse after the previous core-burning phases, iron-group elements are photo-disintegrated \citep{Fowler1964}, e.g. via
	\begin{equation}
	   ^{56}\mathrm{Fe} + \gamma \longrightarrow 13 \,  ^{4}\mathrm{He} + 4 \, n
	\end{equation}
	for the $^{56}\mathrm{Fe}$ iron isotope, producing neutrons, $n$, and helium ions, $^{4}\mathrm{He}$. Since this is an endothermic reaction, the collapse is continued, and as the core temperature further increases, 
	\begin{equation}
	   ^{4}\mathrm{He} + \gamma \longrightarrow 2 \, n + 2 \, p
	\end{equation}
	sets in. With increasing density, the protons, $p$, undergo inverse $\beta$-decay under the emission of electron-neutrinos, $\nu_e$:
		\begin{equation}
	   e^{-} + p \longrightarrow n + \nu_e.
	\end{equation}
	The net result is neutronization of matter, and as nuclear densities are reached, an initially hot, inflated and lepton-rich proto-neutron star (PNS) forms. The PNS is stabilized by repulsive nuclear forces due to nucleon-nucleon interactions, fermionic degeneracy pressure and thermal contributions, and halts further collapse \citep{Burrows1986, Pons1999}. The still infalling outer layers bounce off the PNS, launching an outwardly propagating shock wave. The shock wave propagates against the ram pressure of overlying material, loses momentum due to the photodissociation of the heavy nuclei and stalls. According to the neutrino-driven supernova mechanism \citep{Colgate1966, Bethe1985},  it is the energy transport by (anti-)neutrinos -- produced from the liberation of gravitational binding energy of the contracting PNS via various de-leptonization reactions -- that revives the shock. The revived shock propagates outward, unbinding the stellar mantle layer-by-layer and launching a supernova (SN) explosion.
	
	Is a SN explosion the fate of all massive stars undergoing iron-core collapse at the end of their lives?
	 In this work, we discuss some of the theoretical (Sect. \ref{sec:theo}) and observational (Sect. \ref{sec:example}) arguments 
	 underpinning SN failure and BH formation as another physical outcome of iron-core collapse. %A failed SN may be resulting in stellar-mass black hole (BH) formation. 
	 The sample of observations we analyze here neither prove nor disprove the presence of an event horizon and of a gravitational singularity, which are typically associated with BH formation.  In Sect. \ref{sec:conc} we discuss whether the prediction of geodesic incompleteness and infinite curvature singularities in stellar collapse is an indication of breakdown of General Relativity as the singularity-predicting theory.  
	  The summary given here largely follows \cite{Maltsev2025} and \cite{Maltsev2023} in compressed and revised form -- the interested reader is referred to these papers for a more detailed account. Going beyond, this work is convolved with complementary ideas and  developments on the topic. 	 
	 Our account is biased and limited to our own contribution -- presented during the conference -- to these areas of research. 
	 
	\section{Theoretical arguments}
	\label{sec:theo}
		
	\subsection{Failed SNe}
	\subsubsection{The Chandrasekhar mass limit and gravitational collapse}
	The idea of continued gravitational collapse of a stellar core was explored analytically in \cite{Chandrasekhar1931a, Chandrasekhar1931b}. They considered an idealistic white dwarf model composed of only protons and electrons, which do not interact but give rise to degeneracy pressure, $P$, modeled by a polytropic Equation of State (EoS),
	\begin{equation}
	\label{eq:polytrope}
	P(r) \propto \rho(r)^\gamma,
	\end{equation}
	that depends on the density, $\rho$, and the adiabatic index, $\gamma$, following a gradient with the radial coordinate, $r$. This EoS % eq. (\ref{eq:polytrope}) 
is independent of temperature, therefore -- contrary to the classical ideal gas -- the quantum physical ideal Fermi gas does not expand as it heats up, and therefore does not cool. The collapse sets in when electron velocities become increasingly relativistic, since in this case $\gamma$ decreases from $5/3$ (fully non-relativistic limit) to $4/3$ (ultra-relativistic limit). The condition for this to occur is $M \geq M_\mathrm{Ch}$ where $M$ is the white dwarf mass and $M_\mathrm{Ch}$ is the Chandrasekhar mass, whose value depends on the ratio of the number of free electrons to nucleons. For the gravitational collapse outcome in Newtonian gravity, \cite{Chandrasekhar1931a} predict the formation of a point mass singularity,
	\begin{equation}
	  \rho(0) \rightarrow \infty.
	\end{equation}	 
	However, they point out that this prediction is a likely signature of an incomplete treatment of the EoS. When details of nuclear composition and reactions are taken into account, today's canonical understanding is that white dwarves explode as Type Ia or Type Ia-like SNe either under near-$M_\mathrm{Ch}$ or even sub-$M_\mathrm{Ch}$ conditions \citep{Hillebrandt2013}. In the case of a carbon-oxygen white dwarf, the energy source of the thermonuclear explosion is thought to be runaway carbon fusion under degeneracy support, although the details of the ignition mechanism and precise explosion conditions remain elusive until the present. 
	The effective Chandrasekhar mass, $M_\mathrm{Ch, eff} > M_\mathrm{Ch}$, provides the core-mass condition for gravitational collapse of a stellar core of mass $M$ to set in, when 
	\begin{equation}
	\label{eq:effch}
	M \geq M_\mathrm{Ch,eff},
	\end{equation}
		while taking additional support due to thermal effects into account \citep{Timmes1996}.	Eq. (\ref{eq:effch}) is satisfied, i.e. $M_\mathrm{Ch,eff}$ is actually \textit{exceeded} in three qualitatively different scenarios:
	\begin{enumerate}
	\item the accretion-induced collapse of a white dwarf due to transfer of cool mass e.g. from a binary companion star;
	\item in super-AGB stars with electron-degenerate oxygen-neon-magnesium cores exceeding the mass limit but remaining cool enough not to ignite core-neon burning \citep{Nomoto1980, Nomoto1987};
	\item by iron-cores in massive stars having evolved neon-burning onward through the remaining  core-burning phases.
	\end{enumerate}
In 2), the collapse is triggered by electron-capture onto magnesium and neon nuclei, which reduces the degeneracy support and thus lowers $M_\mathrm{Ch,eff}$. The outcome of the gravitational collapse is NS formation in a SN explosion which is neutrino-driven \citep[e.g.][]{Radice2017} as in the case of iron-core collapse.    
	
	\subsubsection{Non-exploding SNe}
	\paragraph*{3D CCSN simulations:}
	Among the main motivations for conceiving ``failed SNe'' a possible outcome of iron-core collapse is that not all stellar progenitors explode in modern three-dimensional long-term simulations of core-collapse SNe, while including detailed EoS modeling and self-consistent neutrino physics \citep{Burrows2013, Kuroda2018, Walk2020, Kresse2023, Halevi2025, Sykes2025} -- most do, but some don't. Multiple research groups obtain, qualitatively, the same result, with or without rotation, magnetic fields or a general-relativistic treatment of iron-core collapse in the simulation. 
	
	\paragraph*{JJEM:} The jittering jets explosion mechanism (JJEM) \citep{Papish2011} is an alternative model for explaining observed Type II, Ib and Ic core-collapse SNe. According to JJEM, there are no failed SNe and all massive stars undergoing iron-core collapse explode. The explosion is driven by a sequence of jet pairs, which form from intermittent accretion disk around the PNS through magnetic field reconnection events, once enough infalling material from the convective zone -- which carries seed perturbations that are then amplified -- is accreted. At present, JJEM theory lacks a self-consistent hydrodynamical model that follows and resolves the conjectured explosion physics\footnote{For example, in the 3D hydrodynamics CCSN simulation with JJEM-driven explosion from \cite{Baudo2025}, the jets are injected artificially.}. %Its main support is qualitative argument and the phenomenology of a recurrently observed bipolar SN remnant morphology.
	
	\paragraph*{Anticipating final fates:} Accepting both successful and failed SNe as two possible final fate outcomes of iron-core collapse, in \cite{Maltsev2025}, we formulated explodability criteria for the neutrino-driven SN mechanism (hereafter: \texttt{M25}) %. These anticipate, based on
	using summary variables characterizing stellar structure at the onset of iron-core collapse. The criteria were calibrated to the final fate outcomes predicted by the semi-analytical SN model introduced in \cite{M16} (hereafter: \texttt{M16}\footnote{\texttt{M16} takes as input the density, chemical composition, binding energy, sound speed, and entropy profiles from stellar progenitors at the onset of iron-core infall. To assess whether a neutrino-driven SN explosion is successful, \texttt{M16} uses information extracted from these progenitor profiles to estimate variables needed to assess the timescale-based condition \citep{Janka1998, Janka2000} for success of the SN mechanism. This explosion condition requires neutrino heating to be faster than mass advection onto the PNS.}), with parameter choice as in \cite{Schneider2021}, when evaluated over a set of $\sim3,900$ heterogeneous stellar progenitor models -- the largest progenitor sample yet looked at in regard of the explosion-progenitor connection. 
	
	According to \texttt{M25}, failed SNe correlate with progenitor structures characterized by
	\begin{enumerate}
	\item a high central entropy, $s_c$,
	\item a high core compactness, $\xi_\mathrm{2.5}$ (measuring the baryonic mass-radius ratio within the innermost 2.5 $M_\odot$), and
	\item a high $\mu_4 \cdot M_4$ variable,
	\end{enumerate}
while the reverse is true for successful SNe. 
Since its introduction in \cite{OConnor2011}, $\xi_\mathrm{2.5}$ has been used in many works to discriminate SN successes and failures based on a single threshold value. Our analysis stresses that final fate classification based on a single-threshold in any of the three aforementioned variables is not sufficient to faithfully discriminate successful and failed SNe, because these co-exist in the intermediate value range.
 
$M_4$ is the mass coordinate coinciding with the innermost drop in the density distribution outside the iron-core; and $\mu_4$ -- the density gradient near this mass coordinate. Both variables are introduced in \cite{Ertl2016}, who -- based on one-dimensional hydrodynamical SN explosion simulations (\texttt{P-HOTB} code) with parametrized neutrino emission -- found that $M_4$ is a proxy for the PNS mass and $\mu_4$ a proxy for the post-bounce mass accretion rate onto the PNS. 
%We find that a high $\mu_4$ \textit{and} a high $M_4$ -- expressed as the product $\mu_4 \cdot M_4$ --  
If $\mu_4$ and $M_4$ are high, then less time is needed to accrete the required mass onto an (already) massive PNS until it exceeds its maximal stability mass (see Sect. \ref{sec:mns}).
	
	 With three-parameter explodability classification based on threshold values in $\xi_{2.5}$, $s_c$ and $\mu_4M_4$, most \texttt{M16}-predicted final fates can be anticipated, though there remain progenitors in the intermediate value range, for which SN successes and failures still co-exist. For those cases, \texttt{M25} predicts successful explosions if $\mu_4$  is high compared to $\mu_4 M_4$. This is a reverse trend compared to the two-parameter explodability criterion introduced in \cite{Ertl2016} -- hinting at a disagreement on the explosion-progenitor connection between the two underlying SN models, (\texttt{M16} versus \texttt{P-HOTB}). In \cite{Maltsev2025}, we argue in favour of our dissection of final fates in the $(\mu_4M_4, \mu_4)$-plane on grounds of a better agreement with the outcomes of 3D core-collapse SN simulations. Finally, with the four-parameter criterion classifying explodability based on $[\xi_{2.5}, s_c, M_4, \mu_4]$, we obtain a $<1\%$ error compared to the final fate predictions from the direct use of \texttt{M16}. %The advantage of is that final fates can be read off directly from pre-SN summary variables, and thus connected to carbon-oxygen core masses.
			
	\subsection{Maximal NS stability mass}
	\label{sec:mns}
	When the stalled shock is not revived, mass accretion onto the PNS continues, increasing the PNS's gravitational mass, $M_\mathrm{NS}$. That a NS core has a limiting stability mass, $M_\mathrm{NS,max}$, has been suggested in pioneering works from the 1930s \citep{Landau1932, Oppenheimer1938, Oppenheimer1939}, though based on a simplified treatment of NS structure, of microphysics and the EoS. Today, the EoS of neutron-rich matter at baryon densities beyond nuclear saturation remains incompletely known \citep{Lattimer2001}, and thousands of dense-matter EoS candidate models exist \citep[e.g.][]{Koehn2025}. Most if not all predict a limiting $M_\mathrm{NS,max}$, implying that if 
	\begin{equation}
	\label{eq:mns_max}
	M_\mathrm{NS} > M_\mathrm{NS,max},
	\end{equation}
	then a general-relativistic instability sets in. The use of gravitational-wave observations of binary NS mergers and quasi-universal relations\footnote{These relate limiting masses of non-rotating NSs to those of rotating NSs (the latter having an additional source of support) in an EoS-agnostic way.} NSs place the limit at
	\begin{equation}
	M_\mathrm{NS,max} < 2.33 \, \mathrm{M_\odot},
	\end{equation}
	for a non-rotating NS \citep{Rezzolla2018}, though more recent model-dependent estimates are available at present. 
	
	While general-relativistic simulations of iron-core collapse with no shock revival can follow the continued accretion onto the PNS until its mass eventually grows beyond $M_\mathrm{NS,max}$ \citep[e.g.][]{Burrows1988}, the post-instability collapse evolution by definition does not allow for a hydrostatic equilibrium solution, and therefore makes its numerical modeling difficult to handle.
	\subsection{BH formation}
	\subsubsection{The Oppenheimer-Snyder (1939) collapse}
	\cite{OS39} (hereafter: \texttt{OS39} were the first to provide an analytical solution to the post-instability evolution in the eq. (\ref{eq:mns_max})-case, and this seminal work underpins the modern understanding of BH formation.
	In their idealized model, the authors consider the pressureless ($P(r)=0$) free-fall collapse of a dust cloud (of total mass, $M$, and confined within $r \leq r_b$ where $r_b$ is the radial coordinate of its outer boundary), under spherical symmetry conditions. They obtain a \textit{time-evolved} (i.e., contrasting a hydrostatic) solution to the Einstein Field Equations \citep{Einstein1915}, using a coordinate system co-moving with the collapsing matter. In their calculations, \texttt{OS39} impose the condition that the exterior space-time matches the Schwarzschild solution to the gravitational field exterior to a point mass \citep{Schwarzschild1916a}. For the interior gravitational field, \texttt{OS39} derive the formation of an event horizon once the dust cloud contracts to
	\begin{equation}
	r \leq R_S = \frac{2 \, G\, M}{c^2}
	\end{equation}
	where $R_S$ is the Schwarzschild radius. \cite{Schwarzschild1916b}  calculated $R_S$ to be the limiting radius of an incompressible constant-density fluid of mass $M$, beyond which a general-relativistic hydrostatic fluid equilibrium can no more be supported. While for an observer co-moving with the collapsing matter, horizon formation is achieved within finite coordinate time (corresponding to the proper time, $\tau$, of a time-like geodesic), its general-relativistic time delay for an external observer is infinite. %For them, collapsing matter appears to freeze as $r \rightarrow R_S$.
	
	 \texttt{OS39} calculate the asymptotic configuration of the interior gravitational field in the co-moving frame.  The scale factor shrinks to zero and the central density diverges. At $r=0$, local measures of field curvature diverge, such that contraction is continued indefinitely. The worldline of collapsing matter in an observer's co-moving frame cannot be extended beyond a limiting proper time, $\tau_0$,
	\begin{equation}
	\tau \longrightarrow \tau_0,
	\end{equation}
	i.e. a geodesic incompleteness singularity forms, along with the curvature singularity. 

A frame-independent curvature singularity in the gravitational field, persisting under coordinate transformation, is typically identified using the Kretschmann scalar:
\begin{equation}
K = R_{\mu \nu \lambda \rho} R^{\mu \nu \lambda \rho}
\end{equation}	
This quadratic curvature invariant is defined as full contraction of the Riemann curvature tensor, $R_{\mu \nu \lambda \rho}$ with itself, summing over all of its components. In a Schwarzschild space-time, $K$ is finite at $r=r_S$ but infinite at $r=0$. 
	
	\subsubsection{The Penrose (1965) singularity theorem}
An influential objection to the prediction of singularity formation in the \texttt{OS39}-collapse was that it could be an artifact of the spherical symmetry condition imposed \citep{Lifshitz1963}. Their conjectured argument was that nonlinear effects would dominate the interaction between gravitational field and matter, resulting in chaotic dynamics and impeding formation of irregularities in the gravitational field interior to the collapsing object.
Einstein's objection was of even more general kind: he argued that the hydrodynamics ansatz to model properties of matter breaks down at the extreme density conditions, and instead suggested a statistical approach of many-body point masses \citep{Einstein1939}.

These and other objections are addressed by an analytical theorem \citep{Penrose1965} (hereafter: \texttt{P65}), according to which incomplete null geodesics form under very general conditions:
\begin{itemize}
\item the \textit{weak energy condition}: demanding convergence of null-like and time-like vector fields in Lorentzian geometry that underlies General Relativity theory;
\item the \textit{causality condition}: demanding the existence of an initial Cauchy hypersurface, such that GR remains a deterministic theory with no closed null-like or closed time-like curves in the gravitational field; and
\item the \textit{boundary condition}: requiring the formation of a closed future-trapped surface, which does not need to be spherically symmetric or to follow from a fluid-dynamical ansatz.
\end{itemize}
\texttt{P65} is independent of the validity of the Einstein Field Equations and thus also holds in modified gravity theories formulated based on Lorentzian geometry.
	
That there are no ``naked'' singularities, and these are shielded away from external observers by an event horizon, forms the cosmic censorship hypothesis \citep{Penrose1969}.	 

	 \subsubsection{Hydrodynamical simulations}
	 To follow the long-term evolution of a star with a failed SN fate, several numerical schemes have been tested for the treatment of singularity and BH formation following PNS collapse. An example is the excision scheme, which cuts the newborn central BH out of the computational domain but formulates boundary conditions mimicking its gravitational effects. The boundary conditions ensure long-term numerical stability required to evolve the relativistic accretion flow onto the BH \citep[e.g.][]{Sykes2023}. PNS collapse is thus evolved hydrodynamically up to the formation of an apparent horizon, and an excision then placed along its surface. Since the gravitational field and fluid equations point inward, there are no consequences for dynamics outside the BH from not properly evolving the hydrodynamics inside the excision region. The apparent horizon moves throughout the simulation, since as mass is accreted onto it, the excision region increases. As the excision surface is moved, the boundary conditions are redefined accounting for changes in the metric. %A more detailed discussion goes beyond the scope of the work. 
%The central take-away, relevant for this paper, is that 
Long-term hydrodynamical simulations of this kind trace stellar-mass BH growth through the continued accretion of material from the stellar mantle. They therefore provide predictions of final BH masses \citep[e.g.][]{Burrows2024}. Long-term simulations of CCSN explosions also enable the study the fallback-mechanism \citep{Colgate1971} of BH formation, wherein a fraction of SN ejecta mass falls back onto the PNS, thereby pushing it beyond the stability limit \citep[e.g.][]{Chan2020}. A characteristic of the BH formation channel through continued accretion in a failed SN is that it results in a much lower natal kick velocity of the final BH remnant \citep{Burrows2024, Janka2024} compared to an explosively born BH.

 %The Oppenheimer-Snyder type
%dust collapse model fulfills the conditions for the Raychaudhuri-Komar singularity
%theorem to apply, which implies formation of an infinite density point mass provided	 	   
	 \subsubsection{BH mimickers}
	 In \cite{Maltsev2023}, we discuss a number of theoretical constructs that have been suggested as BH mimickers, including boson star- \citep[e.g.][]{Wheeler1955, Visinelli2021} and gravastar-like \citep[e.g.][]{Gliner1966, Mazur2023} systems. These BH mimicker types are based on the premise that there exist yet unexplored EoS effects that re-establish hydrostatic equilibrium after the PNS collapses. Therefore, in such systems the \textit{boundary condition} of \texttt{P65} is not fulfilled. 
	 While the aforementioned systems work within the framework of GR, others are based on alternative gravity theories. % such as those seeking reconciliation of gravity with principles of quantum theory. 
	 An example is the string-theoretic fuzzball \citep{Mathur2002}. The predicted compact remnants have in common that they are bound and dark, but singularity-free and horizonless.
	 
	\section{Observational arguments}\label{sec:example}
	
	\subsection{High-mass X-ray binaries:} One of the early arguments for stellar-mass BH formation is the observation of high-mass X-ray binary systems composed of a dark compact object with an inferred mass exceeding $M_\mathrm{NS,max}$. The pioneering observation was that of \textit{Cygnus X-1} \citep{Bowyer1965, Giacconi1967} within about $\simeq 2.2 \, \mathrm{kpc}$ from the Sun. While on a 5.6 day orbit with an O-type supergiant star acting as donor of binary mass transfer, the  \textit{Cygnus X-1} mass is inferred to be $(21.2 \pm 2.2) \, M_\odot$ from recent work \citep{Miller-Jones2021}. The number of Galactic or extragalactic observations of BH candidates in high-mass X-ray binaries exceeds 60  \citep{Corral-Santana2016} by now. Since the binary experienced a drift of only a few $\mathrm{km \, s^{-1}}$ relative to its Cygnus-OB3 birth association \citep{Mirabel2003}, an explosive origin of \textit{Cygnus X-1} that would impart it a natal kick is unlikely.
	
	\subsection{The red supergiant problem}
	\paragraph*{The lack of high-luminosity RSG progenitors to Type II SNe:}
	Red supergiants (RSGs) are evolved massive stars in a stage past their core-hydrogen burning phase. Expanded by a factor $\simeq 10^3$ compared to their main-sequence sizes, they occupy the cool and luminous part of the Hertzsprung-Russell diagram. According to many detailed models of massive single-star evolution \citep[e.g.][]{Ekström2025}, those less massive than $M_\mathrm{ZAMS}\sim 30 \, M_\odot$ at zero-age-main-sequence (ZAMS) remain in the RSG phase with a hydrogen-rich envelope at the time their iron-core collapses. In this stage, the pre-SN RSGs with a greater carbon-oxygen core mass, $M_\mathrm{CO}$, have a greater bolometric luminosity, $L$ \citep{Temaj2024}. The Humphreys-Davidson (HD) limit \citep{Humphreys1979} is an empirically found upper bound to $L$ of the brightest RSGs, and is estimated to be $\log L/L_\odot \simeq 5.5$ \citep{Davies2018} in the Magellanic Clouds. In a few dozen cases of Type~II SN observations in nearby galaxies, the explosion site has been directly imaged years before the transient detection using space- or ground-based telescopes. Pre-explosion imaging enabled the estimation of the photometric properties of SN progenitors, in particular their effective temperature and their $\log L/L_\odot$. The brightest RSG progenitors yet detected are those of SN2012ec ($\log L/L_\odot = 5.16 \pm 0.07$) \citep{Maund2013}, of SN2009hd ($\log L/L_\odot = 5.13\pm0.23$) \citep{Elias-Rosa2011} and of SN2009kr ($\log L/L_\odot = 5.24\pm0.08$) \citep{Fraser2010}, although the latter two are considered upper limits. 
The lack of observed Type~II SN progenitors at luminosities between the most luminous Type~IIP progenitors and the HD limit defines the RSG problem \citep{Kochanek2008, Smartt2009}. Going beyond direct progenitor imaging, the presence of a RSG problem is also supported by empirical correlations between RSG progenitor photometric variables and observed Type II SN explosion properties \citep{Rodriguez2022}. 

\paragraph*{Failed SNe as solution?}
\cite{Kochanek2014} and \cite{Smartt2015} suggested as a resolution of the problem that most if not all stars with $M_\mathrm{ZAMS} \gtrsim 17\mathrm{-}18 \, M_\odot$ fail to explode at the end of their lives. In \cite{Maltsev2025}, we arrived at a different conclusion, namely that failed SNe do address the RSG problem only partially, since they explain the absence of RSG progenitors only over a narrow band in $\log L/L_\odot$. 

We arrived at this conclusion after predicting the final fate landscape systematically over a model grid \citep{Patton2020} of core evolution carbon-burning onward through the advanced burning phases at variable $M_\mathrm{CO}$ and central carbon mass fraction, $X_C$, at core-carbon ignition. The combination of $M_\mathrm{CO}$ and $X_C$ largely pre-determines the evolution through the advanced burning phases \citep{Laplace2025, Schneider2023, Maltsev2025}. Different massive single-star evolutionary models result in different starting points in the $(M_\mathrm{CO}, X_C$)-plane. We found that regardless of the choice of massive single-star evolutionary model, failed SNe occur over a window narrower than the full $\log L/L_\odot \in (\simeq 5.2,5.5)$-range over which RSG progenitors to Type II SNe are lacking. For example, using the massive single-star models from \cite{Schneider2021, Schneider2023} (hereafter: \texttt{S21} and \texttt{S23}), failed SNe are final fates of RSG progenitors only within the $\log L/L_\odot \in (5.40, 5.45)$- range at solar metallicity, $Z=Z_\odot$, and within the $\log L/L_\odot \in (5.36, 5.40)$- range at $Z=Z_\odot/10$. 

Contrary to \cite{Kochanek2014, Smartt2015}, based on \texttt{S21} and \texttt{S23}, we thus predict a wide window of successful explosions of single-stars with $M_\mathrm{CO}>7.1 \, M_\odot$ (at $Z=Z_\odot$), before a limiting high-mass threshold of $M_\mathrm{CO}\simeq 12.9\mathrm{-}13\,M_\odot$ is reached, beyond which SN progenitors all fail to explode. Our final fate predictions are consistent with 
\begin{itemize}
\item the failed SN interpretation of the \textit{HST}-imaged failed SN candidate\footnote{After the recent \textit{JWST} observations of a luminous infrared source at the same sky location, the interpretation of \textit{N6946-BH1} remains ambiguous: see \cite{Beasor2024} and \cite{Kochanek2024} for two opposing views. An alternative explanation is a stellar merger scenario, discussed, for instance, already in \cite{Adams2017} and in \cite{Kashi2017}.} \textit{N6946-BH1} \citep{Gerke2015}, with an inferred $\log L/L_\odot = 5.40 \pm 0.09$ before disappearing in the optical \citep{Adams2017}.
\item multiple transient observations hinting at successful explosions of SN progenitors with $M_\mathrm{CO} \geq 8.2 \, M_\odot$.
\end{itemize}
The general question whether failed SNe are needed to explain the RSG problem remains debated until the present, since there exist alternative approaches to its resolution -- see \cite{Beasor2026} for a recent review.	
	
	\subsection{Detached BH-star binaries}
	Spectroscopy enabled the detection of a dormant (i.e., $X$-day quiet) BH candidate, \textit{VFTS-243}, of mass $\simeq 10.1 \pm 2.0 \, M_\odot$, on a 10.4 day binary orbit with a luminous companion star \citep{Shenar2022}. Similar to the case of \textit{Cygnus-X1} in high-mass X-ray binary astronomy, the inferred negligible natal kick velocity of the BH candidate in a near-circular binary provides support for a failed SN BH origin \citep{Vigna-Gomez2024}. 
	
	The \textit{Gaia} mission monitors the positions of $\sim2$ billion stars in our Galaxy over years. While it cannot resolve close binary stars, it can detect subtle wobbles of the photocenter caused by the gravitational binary dynamics – even when one of the binary components is dark. \textit{Gaia BH1} \citep{Chakrabarti2023, El-Badry2023} and \textit{Gaia BH2} \citep{Tanikawa2023, El-Badry2023b} are BH candidates of masses $9.62 \pm 0.18$ and $8.9 \pm 0.3$ (in $M_\odot$-units), respectively, identified via \textit{Gaia DR3} astrometry, and further validated via spectroscopic and photometric follow-up.
	
	We find that the clustering of these three BH masses near $\sim 9.3 \, M_\odot$ is well-explained by the window of failed SNe predicted by \texttt{M25}, and thus is not coincidental. %Based on the \texttt{S21, S23} stellar models, 
	\texttt{M25} predicts explodability outcomes to follow characteristic trends with $M_\mathrm{CO}$ that are preserved under $Z$-variation: massive single-stars successfully explode, unless their $M_\mathrm{CO}$ is 
	
\begin{figure}[ht]
		%-------------------
		\begin{center}
			\includegraphics[width=0.99\linewidth]{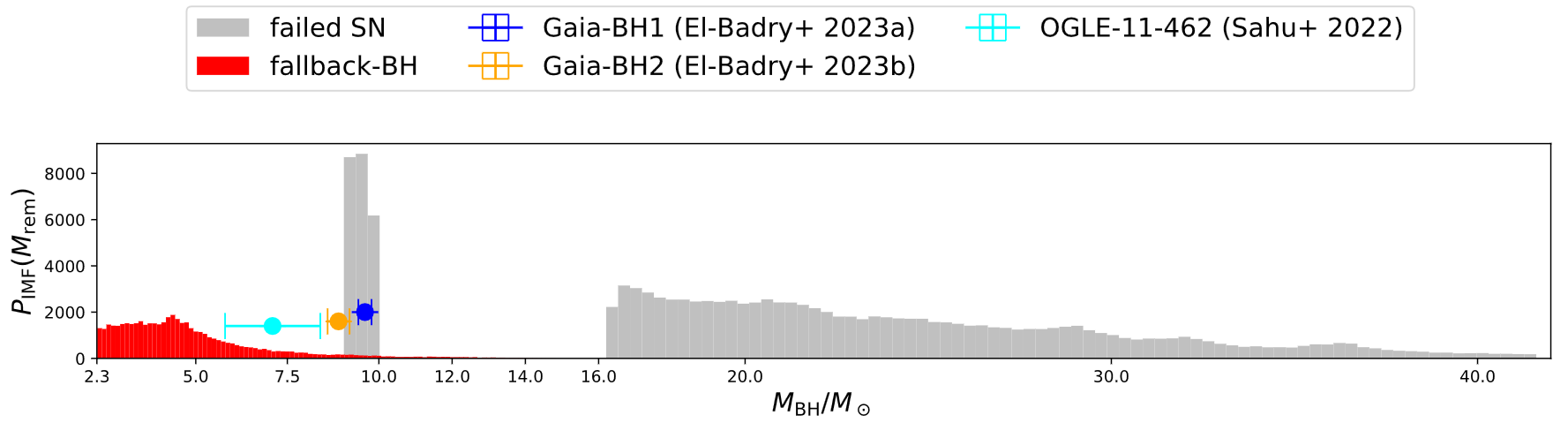}
			\caption{
			The Initial Mass Function \citep{Kroupa2001} (IMF)-weighted $M_\mathrm{BH}$-distribution from single-star (\texttt{S21}) progenitor models at $Z=Z_\odot$ , as predicted by \texttt{M25}. Predictions are compared to the two \textit{Gaia DR3} and one gravitational lensing \textit{OGLE-11-462} \citep{Sahu2022} BH observations. The proper motion of the latter %\texttt{OGLE-11-462} 
       object %, identified via gravitational lensing, 
       is inferred to be $50 \, \, \mathrm{km/s}$, which could have been imparted by a SN natal kick -- making its predicted fallback-BH origin plausible.
				\label{fig:msingle}}
		\end{center}
		%-------------------	
	\end{figure}

	\begin{enumerate}
	\item within a narrow ($\sim 0.6 \, M_\odot$ width) window of failed SNe at intermediate core masses (centered at $\sim 6.3 \, M_\odot$ for $Z=Z_\odot/10$  and at $\sim 6.7 \, M_\odot$ for  $Z=Z_\odot$) or 
	\item above a high-core mass threshold (at $\sim13 \, M_\odot$) toward a domain of failed SN outcomes extending over the remaining progenitor core mass range.
	\end{enumerate}
	Assuming that the final BH mass is given by the helium core mass of the failed SN progenitors, the collapse of the intermediate core mass progenitors results in a BH mass window within which \textit{VFTS-243}, \textit{Gaia BH1} and \textit{Gaia BH2} are all contained (see Fig. \ref{fig:msingle}).
	
	%-------------------
	
$N$-body dynamics simulation studies suggest that the dominant formation channel of detached BH-star binaries is dynamical pairing in dense stellar clusters \citep{Rastello2023, diCarlo2024, Nagarajan2025, Pina2026}. While this idea receives widespread support, \cite{diCarlo2024} do not reproduce the \textit{Gaia BH1} and \textit{Gaia BH2} masses in their setup, and \cite{Rastello2023} invokes repeated dynamical exchanges, collisions and a SN explosion with a weak kick for \textit{Gaia BH1} to explain its observed  mass. Both simulation studies use \cite{Fryer2012} as the underlying BH formation model. Upon this background, the recovery of \textit{VFTS-243}, \textit{Gaia BH1} and \textit{Gaia BH2} masses by \texttt{M25} gains further value.

Furthermore, we suggest that while some of the high-luminosity RSGs missing out as Type II SN progenitors fail to explode, they ``re-appear'' as $\simeq 9.3 \, M_\odot$ BHs, observable in detached binaries. In both contexts,  \texttt{M25} predicts only a narrow failed SN window in $\log L/L_\odot$-range and $M_\mathrm{BH}$-outcomes, though this window happens to be placed where the failed SNe explain observed phenomenology.

	\subsection{Binary BH merger}
	Binary black holes (BBHs) harden by emission of gravitational waves (GWs), which encode the BH component masses, $M_\mathrm{BH,1}$ and $M_\mathrm{BH,2}$, via the chirp mass,
	\begin{equation}
    \mathcal{M}  = \frac{(M_\mathrm{BH,1} \cdot M_\mathrm{BH,2})^{3/5}}{(M_\mathrm{BH,1}+M_\mathrm{BH,2})^{1/5}},
\end{equation}
that can be inferred by fitting merger waveform models to observed data. There are multiple channels for forming BBHs, including the dynamical formation in a dense stellar cluster, isolated evolution of binary or higher multiplicity stellar systems, inspiral in the disks of active galactic nuclei and mergers involving primordial BHs \citep{Mapelli2021, Zevin2021, Mandel2022, Wong2021}.
	
	The growing number of GW observations of BBH mergers by the \textit{LIGO-Virgo-Kagra} (LKV) collaboration constitutes a unique probe of the isolated binary star evolution channel, which likely dominates BBH merger production over the low-mass end of their chirp masses \citep{Mandel2010, Fishbach2020, Broekgaarden2022}. %One of the ways to achieve this is to compare the observed widths and heights of the individual peaks to those predicted with binary population synthesis (BPS) methods, which are sensitive to the physical models adopted for stellar evolution, binary interaction and cosmic star formation history \cite{Schneider2021, Schneider2023, Willcox2026}.
	
The prediction of merger rates and component masses of BBHs produced by the isolated binary evolution channel across cosmic time relies on binary population synthesis models such as \texttt{compas} \citep{Riley2022, compas2025}. Due to computational cost constraints, these do not evolve binary stars up to the onset of iron-core infall but impose an evolutionary cut-off at or near core-carbon exhaustion. Statistical CCSN models are then invoked to predict final fates and compact remnant masses,   using global stellar variables available at the evolutionary cut-off stage.	

In \texttt{M25}, we constructed such a statistical CCSN model, parametrizing the explodability and remnant type outcomes using $M_\mathrm{CO}$, $Z$ and envelope mass loss history (distinguishing hydrogen-rich envelope retaining and stripped-envelope SN progenitors of Type II and Type Ib/Ic SNe, respectively), taking into account effects of binary mass transfer and episodic mass loss (such as the luminous blue variable phase) onto the late-phase evolution of the core. This is novel compared to previously used statistical CCSN models, which typically use the same final fate formalism for single-star and envelope-stripped star progenitors.
According to \texttt{M25}, the failed SN windows in $M_\mathrm{CO}$ smoothly shift toward higher values in $M_\mathrm{CO}$ as $Z$ increases and as the hydrogen-rich envelope is stripped. Due to 1) this shift, 2) the shallower $M_\mathrm{CO}$-to-$M_\mathrm{ZAMS}$ relation in stripped stars compared to single-stars and 3) the IMF, BH production from stripped stars is much less efficient than from single-stars. This is particularly important in the context of GW astronomy, since both components of a BBH merger formed via the isolated binary evolution channel originate  predominantly from stars that lose most of their hydrogen-rich envelope \citep{2010Becl, Belczynski2020}.

\begin{figure}[ht]
		%-------------------
		\begin{center}
			\includegraphics[width=0.7\linewidth]{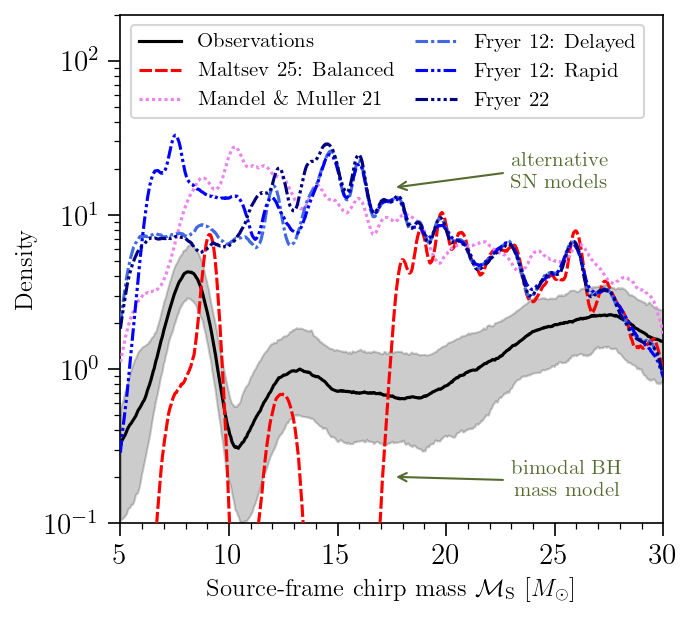}
			\caption{Comparison of the observed to the predicted detectable BBH chirp-mass distributions obtained from applying different CCSN models \citep{Mandel2020, Fryer2012, Fryer2022, Maltsev2025} to an otherwise identical population model from \cite{Willcox2026} of isolated binary star evolution convolved with cosmic star formation history. Fig. courtesy: R. Willcox.
				\label{fig:mchirp}}
		\end{center}
		%-------------------	
	\end{figure}

In \cite{Willcox2026}, % recent work on BBH merger formation via the isolated binary evolution channel, 
we found that \texttt{M25} reproduces the $\sim10\, M_\odot$-dip in the BBH chirp mass distribution observed after the latest \texttt{GWTC-5} \citep{gwtc-5} GW data release, even when the adopted binary evolution and cosmic star formation history models are varied. We also found that, under the same population variations, several other competing CCSN models \citep{Mandel2020, Fryer2012, Fryer2022}) do not reproduce the $\sim10\, M_\odot$-dip, while furthermore overpredicting the BBH merger rate (see Fig. \ref{fig:mchirp}).
According to \texttt{M25}, the $\sim10\, M_\odot$-dip originates from a high-mass dearth in the BH mass function (see also Fig. \ref{fig:msingle}), because the failed SN domains as a function of $M_\mathrm{CO}$ have only a weak dependence on $Z$ and on details of mass loss history.

	%-------------------

Apart from the $\sim10\, M_\odot$-dip, there is strong support for a $\simeq 8 \, M_\odot$-peak and moderate support for $14 \, M_\odot$- and $27 \, M_\odot$-peaks in the observed $\mathcal{M}$-distribution.
In \cite{Willcox2026}, we explain these as originating from LM+LM, LM+HM and HM+HM mergers, where LM is a ``low-mass'' ($M_\mathrm{BH} < 14 \, M_\odot$\footnote{The choice of $14 \, M_\odot$ is arbitrary - it is meant to split contributions to the BH mass function below and above the high-mass dearth (in-between $10\mathrm{-}14\, M_\odot$).}) and HM a ``high-mass'' ($M_\mathrm{BH} > 14\, M_\odot$) BH from a bimodal BH mass distribution predicted by \texttt{M25}. This simple explanation of the BBH $\mathcal{M}$-landscape was already suggested in \cite{Schneider2021, Schneider2023}.

 %Competing statistical CCSN models predict a continuous rather than bimodal BH mass distribution .	
	
While the agreement between our population synthesis predictions and observations is far from perfect, we interpret it as a confirmation of the general picture of stellar-mass BH formation from failed neutrino-driven explosions in massive stars undergoing iron-core collapse. Failed SNe are the dominating BH production channel that supplies 1) the observed $\simeq 8 \, M_\odot$-peak (which we reproduce but overpredict by $\simeq 1 \, M_\odot$ with \texttt{M25}) and 2) most of the HM-merger components.

	%\section{Implications for fundamental physics}
	%\subsection{General Relativity}
	%\subsection{Thermodynamics}

	%-------------------

	%-------------------
	\section{Conclusions}
	\label{sec:conc}
	In this paper, we have reviewed 
	\begin{itemize}
	\item  theoretical arguments for stellar-mass black hole (BH) formation following failure of the neutrino-driven supernova (SN) mechanism in massive stars undergoing iron-core collapse at the end of their lives, and
	\item the observational arguments in its support.
	\end{itemize}
%Once the iron-core, stabilized mainly by electron degeneracy pressure and thermal effects, exceeds its effective Chandrasekahr mass, it collapses. 
The idea that not every core-collapse supernova (CCSN) event results in a successful explosion is motivated by the finding that different research groups simulating CCSNe using multi-dimensional hydrodynamics and detailed input physics obtain non-exploding SNe even when the simulation is continued until late times. In those cases, mass accretion from the outer infalling layers onto the proto-neutron star (PNS) continues until the PNS exceeds its maximal stability mass, $M_\mathrm{NS,max}$. The $M_\mathrm{NS,max}$-threshold depends on the Equation of State (EOS) of dense neutron-rich matter, which is incompletely known but constrained via observations such as NS mergers. When PNS collapse sets in, the ``canonical'' understanding of BH formation suggests the naissance of geodesic incompleteness and curvature singularities in the gravitational field felt by an observer co-moving with the collapsing matter. While the formation of a geodesic incompleteness singularity is supported by an analytical theorem under very general conditions, the formation of an event horizon is conjectured. The numerical treatment of gravitational PNS collapse is challenging, but techniques such as excision enable simulations of accretion flows onto the newborn BH that builds up its mass inside the collapsing star. Such simulations yield predictions of the  final BH mass after star collapse is completed, and this final outcome %can be probed in various ways.
allows us to connect theoretical model predictions to observations of BH masses.
	%\begin{itemize}
	%\item by X-ray astronomy, which characterizes the high-energy emission of mass-accreting compact objects;
	%\item by astrometry and spectroscopy, when a star in a detached binary is accompanied by a dark object;
	%\item by binary BHs which merge under emission of gravitational waves
	%\end{itemize}
%and other techniques. 

To tell successful and failed SNe apart, in \cite{Maltsev2025}, we have formulated an explosion  condition for the neutrino-driven SN mechanism based on four stellar structure variables given at the onset of iron-core infall. Furthermore, we have related final fate and remnant type outcomes to the carbon-oxygen core mass, $M_\mathrm{CO}$, and metallicity, $Z$, of SN progenitor models, while distinguishing hydrogen-rich envelope retaining and envelope-stripped stars. The resulting population-scale statistical CCSN model, \texttt{M25},  proved itself useful for bridging theory and observations, as will be detailed next. 

Observations reveal that there exist compact objects of mass greater than $M_\mathrm{NS,max}$, and different lines of argument favour a failed SN origin for some of them. In the case of \textit{Cygnus X1} and \textit{VFTS 243}, the negligibly low natal kick velocity disfavours an explosive origin of the massive compact remnant.

\texttt{M25} partially addresses the red supergiant (RSG) problem -- the lack of high-luminosity RSG progenitors to observed Type II SNe --
by a narrow window of failed SN outcomes as a function of core mass and thus progenitor luminosity. We believe that their failed explosion is related to the clustering of the \textit{VFTS 243}, \textit{Gaia BH1} and \textit{Gaia BH2} BH masses around $\simeq 9.3 \, M_\odot$, which emerges from the same progenitor core mass window resulting in failed SN outcomes. 

Beyond this failed SN window, \texttt{M25} predicts a wide window of successful explosions, preserved under $Z$ variation and mass loss history of the progenitors. This gives rise to a high-mass dearth in the BH mass function. We find that it is most notably supported by 
\begin{enumerate}
\item the observed $\sim 10\, M_\odot$-dip in the chirp-mass distribution of binary BH mergers and
\item its observed trimodal peak-trough structure, which -- as we argue -- originates from LM+LM, LM+HM and HM+HM  mergers,
\end{enumerate}
where ``LM'' is a $<14 \, M_\odot$ and ``HM'' a $> 14 \, M_\odot$ BH \citep{Willcox2026, Schneider2021, Schneider2023}. %These support BH formation from failed SNe, since 
Statistical analysis %based on only the IMF and in the isolated binary population models 
shows that with  \texttt{M25}, failed SNe dominate the supply of BHs to the main LM+LM peak as well as to the HM-components.

The occurence of failed SNe is not as self-evident as it may seem, since the jittering jets explosion theory \citep{Papish2011} purports that all massive stars explode at the end of their lives.
Having failed SNe accepted, their dominating role in the BH production statistics is neither trivial. For example, \cite{Burrows2025} investigate three qualitatively different channels of explosive BH formation and hypothesize that, statistically, these may be dominating over the failed SN channel when taken together.

The belief that PNS collapse leaves behind a gravitational singularity shielded away by an event horizon is an additional commitment that goes beyond acceptance of SN failure -- especially in light of the fact that the EOS beyond nuclear saturation is not well understood. Our observational analysis is consistent with BH formation in the aforementioned sense, and could be seen as in its support. Though it does not straightforwardly disprove ``naked'' singularities, gravastars, boson stars and other BH mimicker models. As a prerequisite for explaining the multitude of BH candidate observations we compiled, these models would need to be able to recover the build-up of the mimicker mass -- which upon PNS collapse must initially be close to $M_\mathrm{NS,max}$ -- up to the helium core mass of the stellar progenitor.

The observations we investigated do not place constraints on existence of singularity types realized ``in'' a BH, such as geodesic incompleteness (GI) and infinite curvature (IC) as \cite{Oppenheimer1939}-predicted. In \cite{Maltsev2023}, we argue that GI is logically and mathematically independent from IC in the BH space-time. We interpret GI as an innovating hallmark of General Relativity theory -- as a singularity class that is not meaningfully available in Newtonian gravity theory -- and point out it does not contradict principles of quantum theory. By contrast, we argue that IC arises in a general-relativitic collapse modeling as an artifact due to a shortcoming General Relativity (GR) inherits from Newtonian gravity: both gravity theories assume a continuous, non-quantized space-time manifold. A quantization of Lorentzian geometry -- upon which GR is build -- would result in an upper curvature bound. \cite{Markov1982} suggest  
\begin{equation}
R_{\mu \nu \lambda \delta} R^{\mu \nu \lambda \delta} \leq \frac{1}{\ell_P^4},
\end{equation}
assuming that the Planck length, $\ell_P$, is an indivisible quantization unit. In turn, an upper curvature bound would imply a limiting mass-energy density, and thus prevent IC from arising in gravitational collapse.

	%-------------------------------
	%\ack
	%-------------------------------

	%-------------------------------
	% C:/DOC/WORK/TXT/reference/refdef
% aka
% @article{new, crossref = "real"}

\def\prc{Phys. Rev. C}
\def\pre{Phys. Rev. E}
\def\prd{Phys. Rev. D}
\def\jcap{Journal of Cosmology and Astroparticle Physics}
\def\apss{Astrophysics and Space Science}
\def\mnras{Monthly Notices of the Royal Astronomical Society}
\def\apj{The Astrophysical Journal}
\def\aap{Astronomy and Astrophysics}
\def\actaa{Acta Astronomica}
\def\pasj{Publications of the Astronomical Society of Japan}
\def\apjl{Astrophysical Journal Letters}
\def\pasa{Publications Astronomical Society of Australia}
\def\nat{Nature}
\def\physrep{Physics Reports}
\def\araa{Annual Review of Astronomy and Astrophysics}
\def\apjs{The Astrophysical Journal Supplement}
\def\aapr{The Astronomy and Astrophysics Review}
\def\procspie{Proceedings of the SPIE}
\def\pasp{Publications of the Astronomical Society of the Pacific}
\def\aj{The Astronomical Journal}
\def\nphysa{Nuclear Physics A}
\def\ssr{Scientific Studies of Reading}

% short
\def\prc{Phys. Rev. C}
\def\pre{Phys. Rev. E}
\def\prd{Phys. Rev. D}
\def\jcap{Journal of Cosmology and Astroparticle Physics}
\def\apss{Astrophysics and Space Science}
\def\mnras{Mon. Not. R. Astron Soc.}
\def\apj{The Astrophysical Journal}
\def\aap{Astron. Astrophys.}
\def\actaa{Acta Astronomica}
\def\pasj{Publications of the Astronomical Society of Japan}
\def\apjl{Astrophysical Journal Letters}
\def\pasa{Publications Astronomical Society of Australia}
\def\nat{Nature}
\def\physrep{Phys. Rep.}
\def\araa{Annu. Rev. Astron. Astrophys.}
\def\apjs{The Astrophysical Journal Supplement}
\def\aapr{The Astronomy and Astrophysics Review}
\def\prl{Physical Review Letters}

\def\mdash{---}
	\bibliographystyle{ragtime}
	\bibliography{references}
	
	%-------------------------------
\end{document}